%% file: main.tex
\documentclass[lettersize,journal]{IEEEtran}
\usepackage{amsmath,amsfonts}
\usepackage{algorithmic}
\usepackage{algorithm}
\usepackage{array}
\usepackage[caption=false,font=normalsize,labelfont=sf,textfont=sf]{subfig}
\usepackage{textcomp}
\usepackage{stfloats}
\usepackage{url}
\usepackage{verbatim}
\usepackage{graphicx}
\usepackage{cite}
\usepackage{xcolor}
\usepackage{hyperref}
\usepackage{multirow}
\usepackage{booktabs}
\usepackage{threeparttable}
\hypersetup{colorlinks=true, linkcolor=blue, urlcolor=blue, citecolor=blue}
\definecolor{maincolor}{HTML}{009999}

\begin{document}
\title{\fontsize{22}{24}\selectfont Continuous-Depth Neural ODE Modeling for Single-Detector Arrival-Time Estimation in TOF-PET}
\author{Fan Wu, Michiel Wessels, Yulong Yang, Michael Bondin, Johannes Breuer,\\ Martin Judenhofer, Kookjin Lee, and Amit Chakraborty
\thanks{This work did not involve human subjects or animals in its research.}%
\thanks{This work was primarily done during Fan Wu and Yulong Yang's internship at Siemens Foundational Technologies, Princeton, NJ.}
\thanks{Fan Wu and Kookjin Lee are affiliated with the School of Computing and Augmented Intelligence at Arizona State University, Tempe, AZ, USA. (email: \{fanwu8, Kookjin.Lee\}@asu.edu)}
\thanks{Michiel Wessels and Amit Chakraborty are affiliated with Siemens Foundational Technologies, Princeton, NJ, USA. (e-mail: \{michiel.wessels, amit.chakraborty\}@siemens.com)}
\thanks{Yulong Yang is affiliated with the Department of Mechanical and Aerospace Engineering at Princeton University, Princeton, NJ, USA. (e-mail: yulong.yang@princeton.edu)}%
\thanks{Michael Bondin, Johannes Breuer, and Martin Judenhofer are affiliated with Siemens Healthineers, Knoxville, TN, USA. (email: michaelbondin@gmail.com, \{johannes.breuer, martin.judenhofer\}@siemens-healthineers.com)}}
\maketitle
\input{sections/0_abstract}
\input{sections/1_introduction}
\input{sections/2_relatedwork}
\input{sections/3_method}
\input{sections/4_setup}
\input{sections/5_experiments}
\input{sections/6_discussion}
\input{sections/7_conclusion}
\bibliographystyle{IEEEtran}
\bibliography{ref}
\end{document}

%% file: sections/0_abstract.tex
\begin{abstract}
    Accurate detector-level timestamp estimation is important for improving timing performance in time-of-flight positron emission tomography (TOF-PET). Existing learning-based timing methods mainly rely on discrete-depth architectures. In this work, we investigate continuous-depth representation learning for single-detector gamma arrival-time estimation by applying Neural Ordinary Differential Equations (Neural ODEs) to digitized PET detector waveforms. The resulting \textsc{PET-ODENet} combines convolutional feature extraction with continuous-depth latent refinement and predicts an event-level timestamp directly from a single waveform. We train and evaluate the model on 59{,}056 simulated PET waveforms and compare it with conventional CFD and LED methods as well as CNN, Transformer--CNN, and STFT--ResNet baselines. \textsc{PET-ODENet} achieves the lowest FWHM of $88.57\pm0.49$~ps and a bias of $0.87\pm0.64$~ps, improving FWHM by approximately $3.0\%$ over the strongest learning-based baselines while using only 35{,}553 trainable parameters. A two-step \textsc{PET-ODENet-Flash} configuration retains an FWHM of $89.17\pm0.45$~ps while reducing single-waveform CPU inference time from $4.51$~ms to $1.59$~ms. Ablation studies confirm the benefit of ODE-based refinement over encoder-only and discrete convolutional refinement, while additional experiments show consistent performance advantages under reduced sampling rates, increased noise, multi-pulse waveforms, and input time shifts. These results demonstrate that Neural ODE-based continuous-depth modeling provides an accurate and parameter-efficient approach to detector-level PET waveform timing, with a flexible trade-off between timing precision and inference cost.
\end{abstract}

%% file: sections/1_introduction.tex
\section{Introduction}

\IEEEPARstart{A}{ccurate} estimation of gamma arrival time from detector waveforms is a fundamental problem in time-of-flight positron emission tomography (TOF-PET). Improved timing prediction precision reduces the uncertainty in localizing annihilation events along the line of response and can consequently improve image signal-to-noise ratio and reconstruction quality~\cite{karp2008benefit,conti2011focus,schaart2021physics}. Although timing performance is commonly characterized at the system level by coincidence time resolution (CTR), the achievable CTR is ultimately constrained by the timestamp precision of individual detector channels. Accurate single-detector arrival-time estimation is therefore an important detector-level problem with direct implications for TOF-PET performance. 

Conventional timing techniques, such as leading-edge discrimination (LED) and constant-fraction discrimination (CFD), estimate event timestamps from threshold crossings of detector pulses. LED determines the arrival time using a fixed threshold and is therefore sensitive to pulse-amplitude-dependent time walk, whereas CFD reduces this dependence by determining the crossing at a prescribed fraction of the pulse amplitude~\cite{yeom2013optimizing,ruiz2017maximum}. These approaches are computationally efficient but rely on predefined local timing criteria and therefore exploit only a limited portion of the available waveform information. In scintillation detectors, timing information is influenced by scintillation photon statistics, optical transport, photodetector response, front-end electronics, noise, and waveform sampling~\cite{gundacker2016measurement,wieczorek2016analytical,schaart2021physics}. Statistical waveform analyses have further shown that multiple samples, particularly around the pulse onset and rising edge, contain useful timing information beyond a single threshold crossing~\cite{ruiz2017maximum}. This motivates learning-based estimators that can jointly exploit the temporal structure of digitized detector signals. 

Deep learning has increasingly been investigated for waveform-based PET timing. Convolutional Neural Networks (CNNs) learn local timing-sensitive features directly from digitized detector pulses~\cite{berg2018using,maebe2022simulation}. More recent architectures have extended this formulation by combining convolutional feature extraction with Transformer-based sequence modeling~\cite{feng2024transformer}, or by representing detector signals in the time-frequency domain using short-time Fourier transforms (STFTs) and residual networks~\cite{muhashi2024enhancing}. These approaches demonstrate that learned waveform representations can effectively capture timing-relevant signal characteristics through complementary feature representations. Despite their architectural differences, however, they refine waveform representations through a predefined sequence of discrete computational layers. 

Neural Ordinary Differential Equations (Neural ODEs) provide an alternative continuous-depth formulation in which latent representations evolve according to a learned differential equation~\cite{chen2018neural}. Instead of applying a fixed sequence of discrete transformation blocks, Neural ODEs define feature evolution through numerical integration of a continuous latent dynamical system. Continuous-depth models have subsequently been explored for sequential and time-series representation learning~\cite{rubanova2019latent}. In this work, we do not interpret the learned ODE dynamics as an explicit physical model of scintillation. Rather, we investigate whether continuous-depth latent feature evolution provides an effective inductive bias for refining timing-sensitive representations of detector waveforms.

In this work, we investigate Neural ODEs for single-detector gamma arrival-time estimation from digitized PET waveforms and propose \textsc{PET-ODENet}. We focus on whether continuous-depth latent feature evolution can provide an effective alternative to representative discrete-depth architectures for waveform-based timing prediction.

The main contributions of this work are:
\begin{itemize}
    \item We formulate gamma arrival-time estimation from an individual PET detector waveform as a detector-level regression problem, enabling timing prediction without using the waveform from the opposing detector.
    \item We develop a continuous depth, Neural ODE-based  architecture that combines convolutional feature extraction with continuous-depth latent feature evolution for waveform-based arrival-time regression.
    \item We compare the proposed continuous depth model with three representative discrete networks, CNN, Transformer-CNN, and STFT-ResNet, covering complementary time-domain, long-range temporal, and time-frequency representations.
\end{itemize}

%% file: sections/2_relatedwork.tex
\section{Related Work}

\subsection{Conventional PET Timing Methods}

Conventional PET timing methods estimate event timestamps using predefined signal-processing rules. LED assigns a timestamp when the detector pulse crosses a fixed voltage threshold, whereas CFD determines the crossing at a prescribed fraction of the pulse amplitude to reduce amplitude-dependent time walk~\cite{yeom2013optimizing,ruiz2017maximum}. Their low computational complexity has made threshold-based methods widely used for fast timing estimation, but each event is ultimately represented by a small number of local waveform measurements.

Beyond threshold-based timing, statistical approaches have been developed to exploit a larger portion of the digitized detector waveform. In particular, maximum-likelihood estimators model the statistics of waveform samples and combine information from multiple samples to estimate the event time~\cite{van2013sub,ruiz2017maximum}. Such analyses show that timing information is distributed across multiple samples, especially near the pulse onset and rising edge, motivating data-driven approaches that learn timing-sensitive representations directly from digitized signals.

\subsection{Learning-Based PET Waveform Timing}

Deep learning provides an alternative to explicitly designed timing estimators by learning waveform representations directly from data. Berg and Cherry~\cite{berg2018using} demonstrated a CNN-based formulation that predicts TOF directly from a pair of digitized detector waveforms, showing improved coincidence timing resolution relative to LED and CFD. Maebe and Vandenberghe~\cite{maebe2022simulation} subsequently investigated gamma arrival-time estimation at the detector level, using a 3D CNN to process an array of SiPM waveforms from a single monolithic scintillation detector.

More recent work has explored richer representations of PET detector signals. Feng \textit{et al.}~\cite{feng2024transformer} proposed a Transformer-CNN hybrid in which convolutional features are combined with self-attention to capture both local waveform structure and longer-range dependencies. Muhashi \textit{et al.}~\cite{muhashi2024enhancing} transformed detector waveforms into STFT representations~\cite{gabor1946theory} representations and applied a residual network to exploit complementary time-frequency information. Recent approaches have also investigated timestamp assignment from individual detector channels using learning objectives designed around coincidence relationships, further supporting detector-level timing as an alternative to directly regressing coincidence TOF~\cite{avellaneda2026mltiming}.

These studies establish several complementary strategies for learned PET timing: direct time-domain convolution, attention-enhanced temporal modeling, and time-frequency representation learning. In this work, we use CNN, Transformer-CNN, and STFT-ResNet models as representative discrete-depth baselines spanning these three representation strategies. Our objective is not to exhaustively benchmark all existing timing algorithms, but to isolate the effect of replacing conventional discrete feature refinement with a continuous-depth latent representation.

\subsection{Neural Ordinary Differential Equations}

Neural ODEs formulate hidden-state evolution as the solution of an ordinary differential equation parameterized by a neural network~\cite{chen2018neural}, and have been shown to be a powerful model for modeling dynamical systems~\cite{lu2021deep,pepe2022neural,owoyele2022chemnode,wu2024identifying}. A residual network applies a finite sequence of discrete state updates, whereas a Neural ODE defines the evolution of a latent representation over a continuous depth variable and obtains the final representation through numerical integration~\cite{weinan2017proposal,chen2018neural,lu2018beyond,massaroli2020dissecting}. This formulation has motivated continuous-depth models for sequential and irregularly sampled data~\cite{rubanova2019latent,kidger2020neural,de2019gru,li2020scalable}.

Neural ODEs have also been explored in medical imaging and PET-related applications at higher levels of representation. For example, Neural ODE models have been used to forecast pharmacokinetic dynamics from limited early frames in dynamic PET imaging~\cite{hong2023forecasting}, and related formulations have been applied to pharmacokinetic and tumor growth modeling outside of imaging~\cite{lu2021neural,laurie2023explainable}. Continuous-depth formulations have likewise been used for deformable and longitudinal image registration, where voxel trajectories are recovered by integrating a learned velocity field~\cite{wu2022nodeo}, and for segmentation, where the continuous depth variable replaces a fixed stack of convolutional blocks~\cite{pinckaers2019neural}, with a broader account of these applications given in Niu \textit{et al.}~\cite{niu2024applications}. Such applications model temporal evolution at the image or physiological level and are distinct from detector-level signal processing. To the best of our knowledge, continuous-depth Neural ODE architectures have not previously been investigated for gamma arrival-time estimation directly from digitized PET detector waveforms.

Our work focuses on event-level gamma arrival-time regression from an individual detector waveform. Rather than predicting coincidence TOF directly from paired detector signals, the model assigns a timestamp independently to each detector event. Methodologically, we investigate whether continuous-depth latent evolution can provide an effective alternative to discrete waveform representations. We therefore compare the proposed Neural ODEs architecture with three representative baselines, CNN, Transformer-CNN, and STFT-ResNet, covering direct time-domain, attention-enhanced temporal, and time-frequency feature representations, respectively.

%% file: sections/3_method.tex
\section{Methodology}

\subsection{Problem Definition}

Let $x \in \mathbb{R}^{L}$ denote a digitized detector waveform with $L$ temporal samples and $y \in \mathbb{R}$ its corresponding gamma arrival time. We formulate single-detector timing as a regression problem and learn a parametric mapping $f_{\theta}: \mathbb{R}^{L} \rightarrow \mathbb{R}, \hat{y} = f_{\theta}(x),$ where $\hat{y}$ denotes the predicted arrival time. Unlike coincidence-level TOF estimation that may jointly process signals from opposing detectors, our formulation assigns an arrival-time estimate independently from each individual detector waveform.

\subsection{Proposed Architecture}\label{subsec:architecture}

\begin{figure}[b]
    \centering
    \includegraphics[width=\columnwidth]{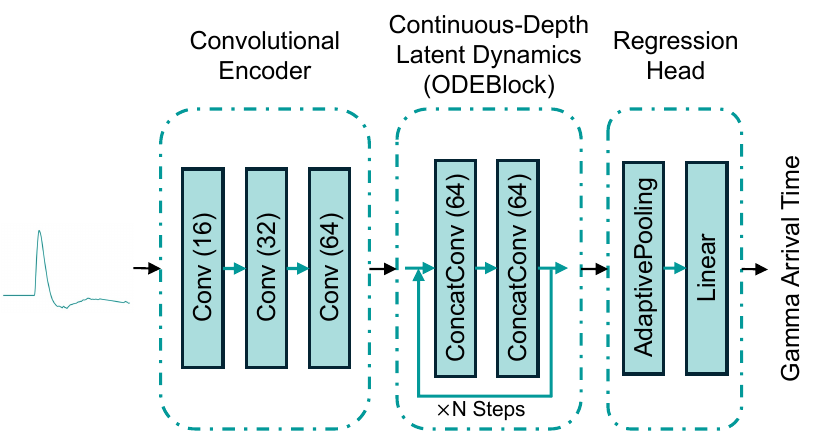}
    \caption{\textsc{PET-ODENet} for single detector arrival time estimation. Input waveforms are embedded using the convolutional encoder $\mathcal{E}_{\omega}$; the resulting representation is iteratively refined through the continuous-depth latent dynamics block $\mathcal{D}_{\phi}$ using a Neural ODE; the final representation is mapped to the gamma arrival time using a regression head $h_{\psi}$ with adaptive pooling.}
    \label{fig:network}
\end{figure}

The proposed model (Figure~\ref{fig:network}) consists of three components: a convolutional encoder $\mathcal{E}_{\omega}$, a continuous-depth latent dynamics module $\mathcal{D}_{\phi}$, and a regression head $h_{\psi}$. Given an input waveform $x$, the encoder extracts a latent feature sequence, the Neural ODE module continuously refines this representation, and temporal aggregation $\mathcal{P}$ converts the resulting sequence into a fixed-dimensional feature vector for regression. The complete model is
\begin{equation}
    \label{eq:architecture}
    \hat{y}
    =
    h_{\psi}
    \left(
    \mathcal{P}
    \left(
    \mathcal{D}_{\phi}
    \left(
    \mathcal{E}_{\omega}(x)
    \right)
    \right)
    \right),
\end{equation}
with learnable parameters $\theta=\{\omega,\phi,\psi\}$. 

\subsubsection{Convolutional Encoder}

The convolutional encoder maps the raw waveform to an initial latent feature sequence,
\begin{equation}
    H_0 = \mathcal{E}_{\omega}(x),
    \qquad
    H_0 \in \mathbb{R}^{C \times L'},
\end{equation}
where $C$ is the latent feature dimension and $L'$ is the encoded temporal resolution. The encoder consists of stacked one-dimensional convolutional transformations and nonlinear activations. Convolution provides a natural front end for detector waveforms because timing-sensitive structures, such as pulse onset and rising-edge patterns, exhibit localized characteristics along the time axis. Instead of relying on manually defined timing descriptors, the encoder integrates the learning of these local features with the task of time-of-arrival regression, while providing an initial state for the subsequent continuous-depth refinement process.

\subsubsection{Continuous-Depth Latent Dynamics (ODEBlock)}
Given the encoded representation $H_0$, we model latent feature refinement using Neural ODEs~\cite{chen2018neural}. Let $H(t)$ denote the latent state at continuous depth $t$. Its evolution is governed by
\begin{equation}
    \frac{\mathrm dH(t)}{\mathrm dt}
    =
    g_{\phi}\bigl(H(t),t\bigr),
    \qquad
    H(0)=H_0,
\end{equation}
where $g_{\phi}$ is a neural vector field parameterized by $\phi$. 
We fix the initial latent depth to $t_0=0$ and integrate the dynamics to the terminal depth $t_T$ such that
\begin{align}
    H(t_T) &= H_0 + \int_{t_0}^{t_T} g_{\phi}\bigl(H(t),t\bigr)\,dt.
\end{align}

Accordingly, the continuous-depth module $\mathcal{D}_{\phi}$ introduced in~\eqref{eq:architecture} is defined as
\begin{equation}
    \mathcal{D}_{\phi}(H_0)
    \equiv
    H(t_T) = \operatorname{ODESolve} \bigl(H_0,g_{\phi},t_0,t_T\bigr).
\end{equation}

Here, $t$ denotes latent network depth rather than the physical time of the detector waveform. The terminal depth $t_T$ determines the integration horizon of the continuous-depth transformation. In our implementation, $g_{\phi}$ is parameterized by a convolutional network operating on the latent feature sequence, with the current depth $t$ explicitly fed into the vector field. The resulting non-autonomous dynamics allow the transformation to vary along the integration trajectory while preserving the temporal structure of the encoded waveform.

\subsubsection{Temporal Aggregation and Regression Head}


The terminal ODE state $H(t_T) \in \mathbb{R}^{C \times L'}$ is first reduced along the temporal dimension using adaptive average pooling. Specifically, the aggregation operator $\mathcal{P}$ maps the latent sequence to a $C$-dimensional feature vector,
\begin{equation}
    z=\mathcal{P}\bigl(H(t_T)\bigr) =
    \frac{1}{L'}\sum_{j=1}^{L'} H(t_T)_{:,j}, \qquad z\in\mathbb{R}^{C}.
\end{equation}
The pooled representation $z$ is then passed through a single fully connected linear layer to predict the gamma arrival time,
\begin{equation}
    \hat{y}=h_{\psi}(z)=\mathbf{w}^{\top}z+b,
\end{equation}
where $\psi=\{\mathbf{w},b\}$ denotes the weight and bias parameters of the regression head. Thus, $\mathcal{P}$ summarizes the temporal latent features by adaptive average pooling, while $h_{\psi}$ maps the resulting event-level representation to the final scalar prediction.


%% file: sections/4_setup.tex
\section{Experimental Setup}
This section lays out the experimental protocol under which \textsc{PET-ODENet} defined above is evaluated against conventional and learning-based timing estimators. All methods receive the same simulated single-detector waveforms, prepared under a common preprocessing step that isolates the signal pulse, with threshold-based timing calibrated on the training data and the discrete-depth architectures configured to the same input. Timing performance is quantified by the width and offset of the residual distribution, and every learning-based model is trained and selected under an identical procedure so that reported differences reflect the estimators rather than the conditions under which they are trained.
\subsection{Dataset and Preprocessing}
The dataset consists of 60{,}000 simulated single-detector PET waveforms from a Monte Carlo model of a detector module representative of those employed in modern PET systems. The module comprises a $5\times5$ array of LSO scintillator crystals of $3.2\times3.2\times20$~mm$^3$, forming a $16\times16$~mm$^2$ detector face, coupled to a $4\times4$ array of $4\times4$~mm$^2$ SiPMs and read out through a single timing channel. Gamma rays impinging perpendicularly on the detector face were generated at a rate of 50~kcps following a Poisson process. For each gamma ray, a Monte Carlo simulation determined the interaction location and the energy deposited in the scintillator. Scintillation photons were then generated with emission times sampled from a bi-exponential scintillation decay model, and their transport through the detector was simulated with an optical Monte Carlo model to obtain their arrival times at the SiPM array. Each detected photon produced a microcell response with a bi-exponential single-photoelectron pulse shape, and the responses of all fired microcells were summed to form the raw timing signal. Gaussian white electronic noise was added, and amplifier and high-pass filter models produced the final waveform. Each waveform is digitized at 10~GS/s into $L=2000$ samples spanning a 200~ns acquisition window, including 50~ns of pre-trigger samples, with the trigger timestamp set by a leading-edge discriminator. The event energy is computed from the total number of fired microcells, and the simulated gamma arrival time serves as the regression target. Waveforms without a valid arrival-time label or whose label lies outside $\mu\pm3\sigma$ of the label distribution are removed. The resulting 59{,}056 samples are partitioned into 50,000 training, 3{,}056 validation, and 6{,}000 test waveforms. The training split is used for optimization and for calibrating the conventional methods, the validation split for model selection and hyperparameter tuning, and the test split is held out for all reported results.

\begin{figure}[t]
    \centering
    \includegraphics[width=\columnwidth]{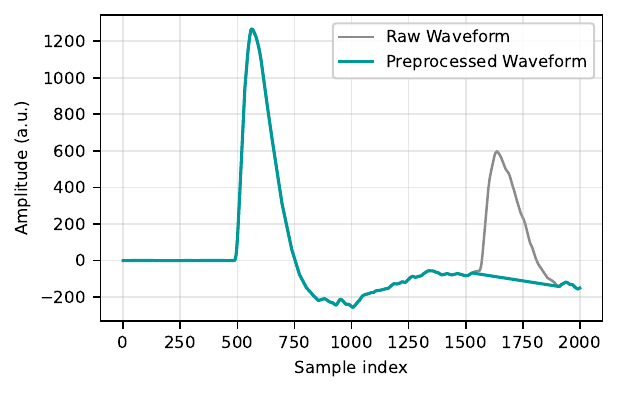}
    \caption{Pileup pulse suppression. The raw waveform (grey) contains a second pulse following the signal pulse to which the arrival-time label refers. Under the nominal condition (teal) the pileup pulse is suppressed. The raw waveform is retained under the unfiltered condition.}
    \label{fig:preprocessed_waveform}
\end{figure}
Of the 59{,}056 retained waveforms, 420 contain more than one pulse, an occurrence known as pulse pile-up. The reference label corresponds to the signal pulse, so pileup pulses carry no timing information about the labeled event and are treated as nuisance components. For these waveforms we suppress each pileup pulse by interpolating between the onset of its rising edge and its return to baseline, as illustrated in Figure~\ref{fig:preprocessed_waveform}. This preprocessing is applied to the waveform before any method-specific transformation, so that every estimator receives the same input. We refer to the resulting data as the nominal condition and to the original waveforms with pileup pulses retained as the unfiltered condition. Since practical readouts handle pile-up in different ways and the suppression applied here is one such choice, we revisit the unfiltered condition in the experimental results to quantify the effect of multi-pulse events on timing performance.
\subsection{Arrival-Time Estimators}
\textsc{PET-ODENet} is compared against two families of estimators. Threshold-based timing, in the form of LED and CFD, provides the conventional reference and is calibrated on the training split. The learning-based family consists of three discrete-depth architectures, CNN~\cite{berg2018using}, Transformer-CNN~\cite{feng2024transformer}, and STFT-ResNet~\cite{muhashi2024enhancing}.

For LED~\cite{knoll2010radiation}, the timestamp is assigned where the rising edge makes a crossing of a fixed absolute threshold, adapted here to positive-polarity pulses, with linear interpolation between the samples immediately below and above the threshold providing sub-sample timing. The threshold is calibrated on the training split by a coarse geometric search followed by local refinement to minimize the timing-error full width at half maximum (FWHM), and a constant timing offset is estimated from the same split. Both quantities are held fixed during test evaluation. We additionally evaluate LED with amplitude time-walk correction~\cite{du2017time}, in which an amplitude-dependent walk term fitted on the training split is subtracted from each LED timestamp.

CFD~\cite{knoll2010radiation} instead acts on a bipolar signal formed from an attenuated copy of the waveform and a delayed copy of the original, in the digital delay-and-attenuate form. The timestamp is assigned at the linearly interpolated zero crossing associated with the rising edge. The attenuation fraction, delay, arming threshold, lookback-window length, and constant timing offset are calibrated on the training split and held fixed during test evaluation. Calibration selects an attenuation fraction of 0.10 for all three seeds.

The learning-based estimators replace fixed timing criteria with timing-sensitive representations learned directly from the digitized waveform. The three baselines are chosen to span direct time-domain convolution, hybrid local and long-range temporal modeling, and time-frequency residual learning, so that the comparison with continuous-depth refinement does not rest on a single representation.

The CNN is the time-domain architecture of Berg and Cherry~\cite{berg2018using}, adapted to single-detector input. Features are extracted using four one-dimensional convolutions with kernel sizes 11, 7, 5, and 5 and output dimensions 64, 64, 128, and 128, with ReLU activations and max pooling. Adaptive average pooling then feeds a fully connected regression head with a 256-dimensional hidden layer and dropout of 0.5.

Transformer-CNN reproduces the hybrid architecture of Feng \textit{et al.}~\cite{feng2024transformer}, in which a convolutional branch extracts local temporal features while a parallel Transformer branch models longer-range dependencies over a strided waveform embedding. The two representations are pooled, projected, and concatenated before the regression head. For settings not fully specified in the original work, the Transformer uses a hidden embedding dimension of 32, eight attention heads, eight encoder layers, a feedforward dimension of 256, and dropout of 0.2.

STFT-ResNet is the one estimator that does not operate on the raw waveform. Following Muhashi \textit{et al.}~\cite{muhashi2024enhancing}, the waveform is converted into an amplitude spectrogram using a window of 5 samples and $n_{\mathrm{fft}}=12$ Fourier points per local spectrum, and the first seven frequency bins are retained as input. Three residual blocks with channel dimensions 256, 512, and 1024 process this representation, followed by global average pooling and linear regression.

\textsc{PET-ODENet} is configured as described in Section~\ref{subsec:architecture}. The convolutional encoder has three one-dimensional layers with output dimensions 16, 32, and 64, the first with kernel size 3 and stride 1 and the remaining two with kernel size 4, stride 2, and padding 1. The vector field $g_{\phi}$ consists of two one-dimensional convolutional layers with an intermediate ReLU activation, with the depth variable $t$ concatenated as an additional channel. Integration is performed over $\left[0, t_{T}\right]$ with $t_{T}=1$, and global average pooling over $H\left(t_{T}\right)$ is followed by a linear regression layer. Two configurations of this architecture are evaluated and differ only in the number of explicit Euler steps. \textsc{PET-ODENet} integrates with eight steps and serves as the reference configuration. \textsc{PET-ODENet-Flash} integrates with two, which reduces inference cost at a small loss in timing precision. The two share the same parameter count, since the step count introduces no parameters.
\subsection{Evaluation Metrics}
Timing performance is assessed through the distribution of the prediction residual
\begin{equation} 
    r_{i} = \hat{y}_{i} - y_{i},
\end{equation} 
computed for every waveform in the evaluation set. Two statistics of this distribution are reported. The FWHM characterizes the dispersion of timing errors and is obtained by fitting a Gaussian to the residual histogram and converting the fitted standard deviation $\sigma$ through
\begin{equation} 
    \text{FWHM} = 2\sqrt{2\ln 2}\,\sigma\approx2.355\sigma. 
\end{equation} 
The bias characterizes the systematic offset of the predictions and is the mean residual, 
\begin{equation} 
    \text{Bias} = \frac{1}{N}\sum_{i=1}^{N}r_{i}.
\end{equation} 
Lower FWHM indicates higher timing precision and bias closer to zero indicates smaller systematic error.

Since the practical significance of detector-level timing lies in the coincidence time resolution it supports, we additionally derive the CTR expected for two independent, identical detectors following the construction of Maebe and Vandenberghe~\cite{maebe2022simulation}. The coincidence time difference between two such detectors is the difference of two independent draws from the residual distribution, whose density is the residual density convolved with its reflection about zero. A Gaussian kernel density estimate $\hat{p}$ of the single-detector residuals, with bandwidth set by Scott's rule~\cite{scott1992multivariate}, is convolved with its reflection, and the derived CTR is the FWHM read directly from the resulting density.
Concretely,
\begin{equation}
    \text{CTR} = \text{FWHM}\left(\hat{p}*\hat{p}^{-}\right), \quad \hat{p}^{-}\left(r\right) = \hat{p}\left(-r\right),\label{eqn:synth_ctr}
\end{equation}
where $*$ denotes the convolutional operator. This construction uses the complete residual distribution rather than the Gaussian fit and requires no pairing of individual events, so it is free of the variability that arbitrary event pairing would introduce.

Beyond timing, each learning-based estimator is characterized by its number of trainable parameters and by its single-waveform inference time, measured as the wall-clock time to produce one timestamp from one waveform on CPU. Together these place the timing metrics against the cost of obtaining them.
\subsection{Training and Implementation Details}
All learning-based estimators are trained under a single protocol. Labels are standardized with training statistics, $\tilde{y}=\left(y-\mu_{\mathrm{train}}\right)/\sigma_{\mathrm{train}}$, where $\mu_{\mathrm{train}}$ and $\sigma_{\mathrm{train}}$ are the mean  and population standard deviation of the 50,000 training labels, and the same statistics are applied unchanged to the validation and test splits. The training objective is the Huber loss on the standardized residual $\tilde{r}=\hat{\tilde{y}}-\tilde{y}$,
\begin{equation} 
    L_{\delta}(r) = \begin{cases} 
    \frac{1}{2}r^{2}, & |r|\leq\delta,\\ 
    \delta\left(|r|-\frac{1}{2}\delta\right), & |r|>\delta, 
    \end{cases} 
\end{equation}
with $\delta = 0.5$, which behaves as a squared error near zero while bounding the influence of the large residuals in the tails. Checkpoints are selected on the validation split by a composite criterion that combines the optimization objective with the absolute timing error,
\begin{equation}
    \mathrm{S}_{\mathrm{val}} = 0.5\,L_{\mathrm{val}} + 0.5\,\mathrm{MAE}_{\mathrm{val}},
\end{equation}
where $L_{\mathrm{val}}$ is the validation Huber loss in standardized label space and $\mathrm{MAE}_{\mathrm{val}}$ the validation mean absolute error in picoseconds, so that the second term is the error expressed in nanoseconds. The score is smoothed across epochs with an exponential moving average of decay 0.8, $E_{t}=0.2S_{t}+0.8E_{t-1}$ with $E_{1}=S_{1}$, and the checkpoint with the lowest smoothed score is retained for test evaluation.

Optimization uses AdamW~\cite{loshchilov2017decoupled} with weight decay $10^{-4}$, base learning rate of $10^{-4}$, batch size of 32, and at most 300 epochs. Linear learning rate warm-up is performed over the first 10 epochs followed by cosine annealing over the remaining 290. The fusion and regression parameters of Transformer-CNN use a learning rate of $3\times10^{-4}$, while all other parameter groups use the base rate. All experiments are implemented in PyTorch~\cite{paszke2019pytorch} and run on a cluster node with one NVIDIA L4 GPU, an eight-thread partition of an AMD EPYC 7R13 CPU, and 32 GB of DDR4-3200 ECC RAM. Inference times are measured on the same CPU partition with one waveform per call and no additional background tasks.

Every learning-based estimator is trained under three fixed random seeds (0, 1, and 2), which seed the Python, NumPy, PyTorch, and CUDA generators and thereby control all stochastic operations in training. The conventional estimators are calibrated once per seed on a 5,000-event subset of the training split by deterministic grid searches that minimize the Gaussian-fit FWHM of the calibration residuals. All reported values are computed on the held-out test split and given as the mean and standard deviation over the three seeds.

%% file: sections/5_experiments.tex
\begin{table*}[t]
    \centering
    \caption{Detector-Level Timing Performance and Computational Cost under the Nominal Test Condition}
    \label{tab:main_results}
    \begin{threeparttable}
    \begin{tabular}{lccccc}
        \toprule
        Method & Input & Parameters & FWHM (ps) & Bias (ps) & Inf. T (ms)\\
        \midrule
        CFD & Raw & - & 130.34$\pm$1.74 & 2.77$\pm$0.55 & 0.13$\pm$0.04 \\
        LED & Raw & - & 108.83$\pm$1.53 & 1.32$\pm$0.10 & 0.10$\pm$0.03 \\
        LED Corrected & Raw & - & 105.91$\pm$2.03 & 1.03$\pm$0.34 & 0.19$\pm$0.05\\
        \midrule
        CNN~\cite{berg2018using} & Raw & \textcolor{maincolor}{\underline{\smash{185,921}}} & 92.50$\pm$0.96  & 0.97$\pm$0.21 & \textcolor{maincolor}{\underline{\smash{2.58$\pm$0.76}}}\\
        Transformer-CNN~\cite{feng2024transformer} & Raw & 510,049 & 91.30$\pm$2.31 & 2.37$\pm$1.99 &  16.42$\pm$1.72 \\
        STFT-ResNet~\cite{muhashi2024enhancing} & STFT & 6,831,105 & 91.27$\pm$1.27 & 1.67$\pm$1.72 & 30.05$\pm$2.32\\
        \midrule
        \textsc{PET-ODENet} & Raw & \textcolor{maincolor}{\textbf{35,553}} & \textcolor{maincolor}{\textbf{88.57$\pm$0.49}} & \textcolor{maincolor}{\textbf{0.87$\pm$0.64}} & 4.51$\pm$0.76\\
        \textsc{PET-ODENet-Flash} & Raw & \textcolor{maincolor}{\textbf{35,553}} & \textcolor{maincolor}{\underline{\smash{89.17$\pm$0.45}}} & \textcolor{maincolor}{\underline{\smash{0.94$\pm$0.49}}} & \textcolor{maincolor}{\textbf{1.59$\pm$0.44}}\\
        \bottomrule
    \end{tabular}
    \begin{tablenotes}[para,flushleft]
        \footnotesize
        \textit{Note:} Unless otherwise specified, here and in all subsequent tables, Inf. T denotes single-waveform CPU inference time, Parameters denotes total trainable network parameter reported by PyTorch, and best and second-best mean values among the learning-based estimators are bolded and underlined, respectively.
    \end{tablenotes}
    \end{threeparttable}
\end{table*}
\section{Experimental Results}
We next evaluate whether the continuous-depth formulation of \textsc{PET-ODENet} translates into measurable improvements in single-detector arrival-time estimation. The results address three questions. First, we determine whether \textsc{PET-ODENet} improves detector-level timing precision and the corresponding derived coincidence time resolution relative to conventional and discrete-depth estimators, while retaining a favorable balance of model size and inference cost. Second, we test whether this advantage persists without retraining under controlled perturbations that more closely reflect variation in practical acquisition. Third, we use targeted ablations to establish whether the improvement arises specifically from the ODE-based refinement mechanism and to characterize how the integration horizon, discretization, and numerical solver affect the resulting timing performance.
\subsection{Detector-Level Timing Performance}
The nominal test condition provides a common basis for comparing the precision of single-detector arrival-time estimation across \textsc{PET-ODENet} and the baseline estimators. As shown in Table~\ref{tab:main_results}, \textsc{PET-ODENet} yields the narrowest residual distribution, with an FWHM of 88.57$\pm$0.49 ps, roughly 3\% below the two strongest discrete-depth baselines, Transformer-CNN and STFT-ResNet. This improvement is obtained with approximately 14 and 192 times fewer trainable network parameters than Transformer-CNN and STFT-ResNet, respectively. Both comparisons demonstrate that the continuous-depth refinement produces a narrower timing-error distribution without relying on a larger network. The mean bias of \textsc{PET-ODENet} also remains below 1 ps, indicating that the gain in precision is not accompanied by a systematic timing offset.

\begin{table}[b]
    \centering
    \caption{Synthetic Coincidence Time Resolution for Two Independent, Identical Detectors}
    \label{tab:2detector_performance}
    \begin{tabular}{lc}
        \toprule
        Method & CTR (ps)\\
        \midrule
        CFD & 182.23$\pm$2.67\\
        LED & 150.83$\pm$3.23 \\
        LED Corrected & 145.19$\pm$1.21\\
        \midrule
        CNN & 133.27$\pm$1.00\\
        Transformer-CNN & 131.56$\pm$3.79\\
        STFT-ResNet & 129.00$\pm$1.93\\
        \midrule
        \textsc{PET-ODENet} & \textcolor{maincolor}{\textbf{127.48$\pm$1.28}}\\
        \textsc{PET-ODENet-Flash} & \textcolor{maincolor}{\underline{\smash{127.65$\pm$1.27}}}\\
        \bottomrule
    \end{tabular}
\end{table}

The conventional threshold-based estimators occupy a different operating point. Their inference times are roughly an order of magnitude lower, but their residual widths remain above 105 ps, leaving a clear precision gap relative to every learning-based method. Within the learning-based group, \textsc{PET-ODENet} is slower than CNN but considerably faster than Transformer-CNN and STFT-ResNet while providing the best timing precision. The reference configuration therefore offers a favorable balance between residual width, computational cost, and model size rather than improving one quantity through a disproportionate increase in the others.

\textsc{PET-ODENet-Flash} shows that this balance can be shifted toward lower latency without changing the model parameterization. Reducing the integration from eight Euler steps to two produces a 2.8-fold reduction in single-waveform CPU inference time for an increase of only 0.60 ps in FWHM. The Flash configuration is the fastest of the learning-based estimators and remains more precise than each discrete-depth baseline, providing a lower-latency operating point when inference speed is prioritized over the final increment in timing precision.

The derived coincidence analysis preserves the same ordering. For each estimator, the synthetic CTR in Table~\ref{tab:2detector_performance} is obtained from the held-out single-detector residuals alone. A kernel density estimate of the residual distribution is convolved with its reflection about zero, as defined in~\eqref{eqn:synth_ctr}. This operation yields the distribution of the time difference between two independent, identical detectors, and the CTR is the FWHM of the resulting density. \textsc{PET-ODENet} gives the lowest synthetic CTR, while \textsc{PET-ODENet-Flash} remains nearly indistinguishable from the reference configuration, indicating that most of the detector-level advantage is retained when two independent detector responses are combined. The derived CTR also exposes information that the Gaussian-fit FWHM alone does not capture. Because the coincidence calculation uses the complete residual density rather than the fitted width, this difference is consistent with heavier tails in the CFD timing errors. The reported values nevertheless remain derived estimates for two independent, identical detectors rather than direct coincidence measurements.
\subsection{Timing Robustness}
The nominal condition fixes the sampling rate, noise level, pulse position, and pileup pulse content of the test waveforms, and the timing advantage established under it is next tested against controlled departures from each. All learning-based estimators are trained once on the nominal data and evaluated unchanged under every perturbation. No model is retrained or otherwise adapted, and target labels remain unchanged except in the time-shift experiment, where they are displaced by the same amount as the waveform. These comparisons therefore test whether the result established in Tables~\ref{tab:main_results} and \ref{tab:2detector_performance} is preserved under altered acquisition conditions, rather than whether each estimator can be re-optimized for them.

\begin{table}[b]
    \centering
    \caption{Effect of Reduced Sampling Rate on Detector-Level Timing Performance}
    \label{tab:ode_subsampling}
    \setlength{\tabcolsep}{3pt}
    \begin{tabular}{llcc}
        \toprule
        GS/s & Method & FWHM (ps) & Bias (ps) \\
        \midrule
        \multirow{5}{*}{5.0} & CNN & 90.47$\pm$0.35 & 0.77$\pm$0.38\\
        & Transformer-CNN & 90.13$\pm$0.70 & 2.87$\pm$1.57\\
        & STFT-ResNet & 90.03$\pm$0.32 & 3.60$\pm$1.47\\
        & \textsc{PET-ODENet} & \textcolor{maincolor}{\textbf{88.67$\pm$0.25}} & \textcolor{maincolor}{\textbf{0.60$\pm$0.20}}\\
        & \textsc{PET-ODENet-Flash} & \textcolor{maincolor}{\underline{\smash{88.99$\pm$0.05}}} & \textcolor{maincolor}{\underline{\smash{0.73$\pm$0.54}}}\\
        \midrule
        \multirow{5}{*}{2.5} & CNN & 90.72$\pm$0.56 & 0.77$\pm$0.57\\
        & Transformer-CNN & 98.97$\pm$4.84 & 2.90$\pm$1.07\\
        & STFT-ResNet & 93.40$\pm$0.85 & 3.70$\pm$2.46\\
        & \textsc{PET-ODENet} & \textcolor{maincolor}{\textbf{88.80$\pm$0.62}} & \textcolor{maincolor}{\textbf{0.70$\pm$0.41}}\\
        & \textsc{PET-ODENet-Flash} & \textcolor{maincolor}{\underline{\smash{89.45$\pm$0.44}}} & \textcolor{maincolor}{\underline{\smash{0.75$\pm$0.54}}}\\
        \midrule
        \multirow{5}{*}{1.0} & CNN & 95.27$\pm$0.67 & \textcolor{maincolor}{\underline{\smash{0.73$\pm$0.40}}}\\
        & Transformer-CNN & 95.23$\pm$0.55 & 1.37$\pm$0.76\\
        & STFT-ResNet & 96.60$\pm$0.85 & 2.97$\pm$0.71\\
        & \textsc{PET-ODENet} & \textcolor{maincolor}{\textbf{94.48$\pm$0.43}} & \textcolor{maincolor}{\textbf{0.65$\pm$0.52}}\\
        & \textsc{PET-ODENet-Flash} & \textcolor{maincolor}{\underline{\smash{94.86$\pm$0.63}}} & \textcolor{maincolor}{\underline{\smash{0.73$\pm$0.54}}}\\
        \bottomrule
    \end{tabular}
\end{table}

\subsubsection{Sampling Rate}
The simulated waveforms are digitized at 10 GS/s, a 100 ps sample spacing that is finer than the digitization available in most practical PET detector readout systems, so the first test examines whether the timing improvement depends on this dense grid. The waveforms are uniformly subsampled to 5, 2.5, and 1 GS/s without interpolation and passed to the trained estimators unchanged. As shown in Table~\ref{tab:ode_subsampling}, \textsc{PET-ODENet} retains the lowest FWHM at all three rates. Its timing precision changes little between 5 and 2.5 GS/s, indicating that the nominal advantage does not depend on the densest sampling grid, whereas Transformer-CNN and STFT-ResNet already degrade noticeably at 2.5 GS/s. At 1 GS/s every estimator loses precision, consistent with the reduced temporal information available on the coarser grid, but \textsc{PET-ODENet} nevertheless remains the most precise estimator with a small bias across all tested sampling rates.

\begin{table}[t]
    \centering
    \caption{Effect of Increased Electronic Noise on Detector-Level Timing Performance}
    \label{tab:ode_noise}
    \setlength{\tabcolsep}{3pt}
    \begin{tabular}{llcc}
        \toprule
        Noise & Method & FWHM (ps) & Bias (ps) \\
        \midrule
        \multirow{5}{*}{1.5} & CNN & 95.61$\pm$0.39 & 1.33$\pm$0.21\\
        & Transformer-CNN & 95.09$\pm$2.02 & 2.67$\pm$1.78\\
        & STFT-ResNet & 96.51$\pm$1.11 & 1.99$\pm$1.52\\
        & \textsc{PET-ODENet} & \textcolor{maincolor}{\textbf{93.07$\pm$0.13}} & \textcolor{maincolor}{\textbf{1.08$\pm$0.69}}\\
        & \textsc{PET-ODENet-Flash} & \textcolor{maincolor}{\underline{\smash{93.68$\pm$0.78}}} & \textcolor{maincolor}{\underline{\smash{1.21$\pm$0.55}}}\\
        \midrule
        \multirow{5}{*}{2.0} & CNN & 98.23$\pm$0.83 & 2.10$\pm$0.21\\
        & Transformer-CNN & 99.15$\pm$2.65 & 2.62$\pm$2.55\\
        & STFT-ResNet & 102.60$\pm$3.56 & 4.81$\pm$2.39\\
        & \textsc{PET-ODENet} & \textcolor{maincolor}{\textbf{96.48$\pm$0.36}} & \textcolor{maincolor}{\textbf{1.32$\pm$0.21}}\\
        & \textsc{PET-ODENet-Flash} & \textcolor{maincolor}{\underline{\smash{97.14$\pm$1.42}}} & \textcolor{maincolor}{\underline{\smash{1.57$\pm$0.43}}}\\
        \midrule
        \multirow{5}{*}{3.0} & CNN & 105.27$\pm$1.26 & 3.70$\pm$0.51\\
        & Transformer-CNN & 107.24$\pm$3.86 & 4.14$\pm$1.43\\
        & STFT-ResNet & 107.58$\pm$3.88 & 5.36$\pm$2.40\\
        & \textsc{PET-ODENet} & \textcolor{maincolor}{\textbf{104.60$\pm$1.22}} & \textcolor{maincolor}{\textbf{1.10$\pm$0.68}}\\
        & \textsc{PET-ODENet-Flash} & \textcolor{maincolor}{\underline{\smash{104.96$\pm$1.86}}} & \textcolor{maincolor}{\underline{\smash{3.61$\pm$0.94}}}\\
        \bottomrule
    \end{tabular}
\end{table}

\subsubsection{Electronic Noise}
\begin{figure}[b]
    \centering
    \includegraphics[width=\columnwidth]{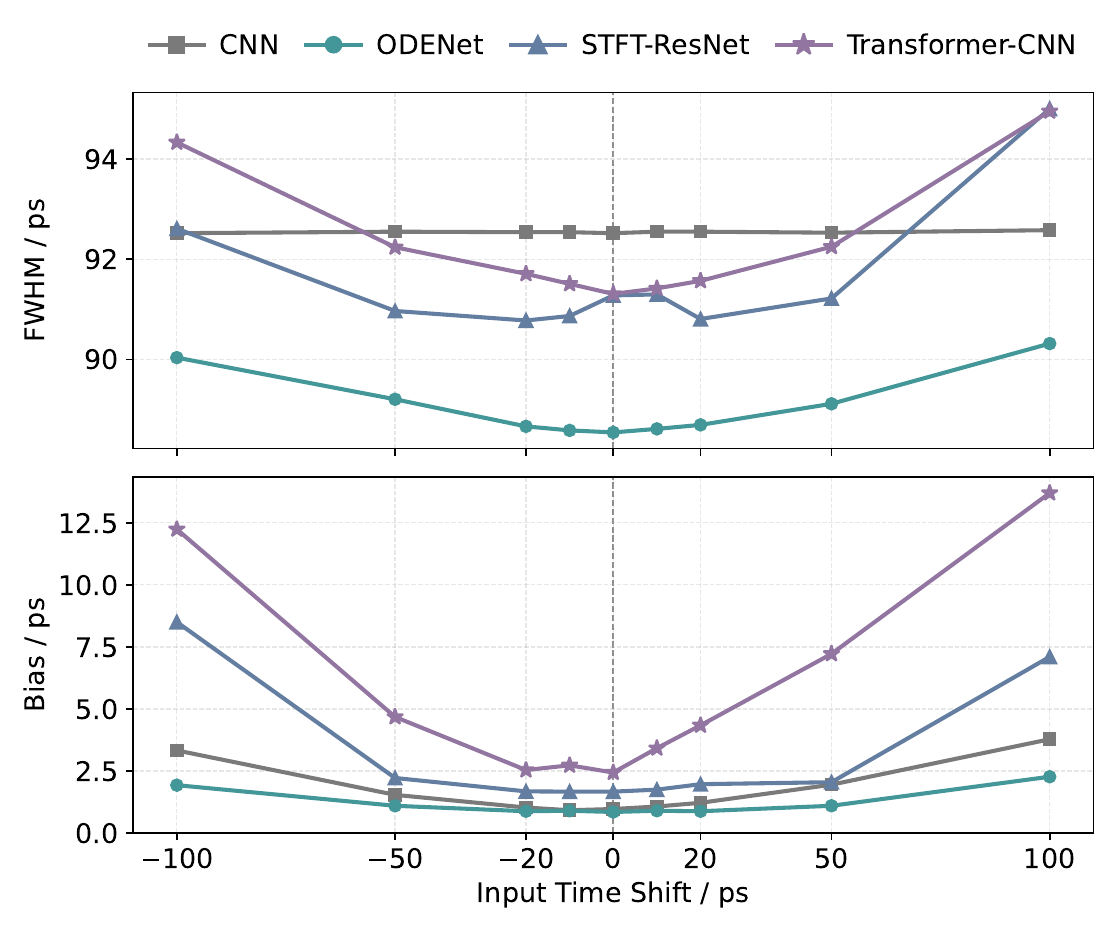}
    \caption{Effect of waveform time shift on detector-level timing performance. FWHM (top) and bias (bottom) of each learning-based estimator after shifting the test waveforms and their target labels by up to ±100 ps without retraining.}
    \label{fig:timeshift_comparison}
\end{figure}
Whereas subsampling reduces temporal density, added electronic noise directly perturbs the local waveform structure used to estimate the arrival time. Baseline-noise statistics are estimated exclusively from the training data and held fixed during test evaluation. A common pre-trigger interval $\mathcal{B}$, selected to precede the signal pulse, is applied to all waveforms. For waveform $x_i$, the baseline $\beta_i$, and robust noise scale $\sigma_{\mathrm{n},i}$ are calculated as 
\begin{gather} 
    \beta_{i} = \operatorname{median}_{n\in\mathcal{B}} x_i[n],\\
    \sigma_{\mathrm{n},i} = 1.4826 \operatorname{median}_{n\in\mathcal{B}} \left|x_i[n] - \beta_i\right|. 
\end{gather} 
A reference noise power spectral density (PSD) is obtained from the median Fourier power spectrum of the training-set baseline segments, with the DC component removed. For each test waveform, an independent Gaussian sequence $\eta_{i}[n]$ was shaped according to this PSD and normalized to zero mean and unit RMS. The perturbed waveform was then defined as 
\begin{equation} 
    x_i^{(m)}[n] = x_{i}[n] + \sigma_{\mathrm{n},i}\sqrt{m^2 - 1}\,\eta_i[n]. 
\end{equation} 

The total noise level is thus $m$ times the estimated baseline level, and we evaluate $m\in\{1.5,2.0,3.0\}$. As summarized in Table~\ref{tab:ode_noise}, the residual distributions broaden for every estimator as $m$ increases, but \textsc{PET-ODENet} retains the lowest FWHM at each level. Its bias also remains comparatively stable, while larger systematic offsets emerge for several of the discrete-depth estimators. The FWHM margin narrows under the strongest perturbation, so these results do not imply invariance to noise. They show instead that the timing advantage remains present as signal quality deteriorates.

\subsubsection{Waveform Time Shift}
The time-shift sweep in Figure~\ref{fig:timeshift_comparison} tests whether the comparison depends on the pulse occupying the position encountered during training. The test waveforms are translated by up to $\pm$100 ps, with the target labels shifted by the same amount. \textsc{PET-ODENet} maintains the lowest FWHM and smallest absolute bias throughout the sweep. The CNN residual width remains comparatively stable owing to its translational equivariance but stays above that of \textsc{PET-ODENet}, whereas Transformer-CNN and STFT-ResNet degrade more at the largest displacements. The nominal timing gain therefore does not arise solely from a fixed alignment between the detector pulse and the acquisition window.

\subsubsection{Pileup pulses}
The nominal preprocessing suppresses pileup pulses that do not correspond to the labeled event, so the unfiltered condition is a direct test of whether the main result depends on this preprocessing choice. When the pileup pulses are retained, Table~\ref{tab:multipeak_results} shows that \textsc{PET-ODENet} maintains the lowest FWHM and smallest absolute bias among the learning-based estimators and \textsc{PET-ODENet-Flash} stays within 0.3 ps of it, both with only small changes relative to their nominal-condition performance. The comparative advantage is therefore preserved when nuisance pulse structure remains in the waveform rather than being removed before arrival-time estimation.

\begin{table}[t]
    \centering
    \caption{Effect of Retained Pileup Pulses on Detector-Level Timing Performance}
    \setlength{\tabcolsep}{3pt}
    \label{tab:multipeak_results}
    \begin{tabular}{lccc}
        \toprule
        Method & FWHM (ps) & Bias (ps)\\
        \midrule
        CNN & 92.57$\pm$1.55 & 1.03$\pm$0.68\\
        Transformer-CNN & 90.07$\pm$0.96 & 1.33$\pm$0.35\\
        STFT-ResNet & 90.83$\pm$1.17 & 3.40$\pm$2.29\\
        \midrule
        \textsc{PET-ODENet} & \textcolor{maincolor}{\textbf{88.87$\pm$0.25}} & \textcolor{maincolor}{\textbf{0.93$\pm$0.49}}\\
        \textsc{PET-ODENet-Flash} & \textcolor{maincolor}{\underline{\smash{89.08$\pm$0.47}}} & \textcolor{maincolor}{\underline{\smash{1.00$\pm$0.78}}}\\
        \bottomrule
    \end{tabular}
\end{table}

Taken together, these controlled tests show that the timing improvement established under the nominal condition is not confined to a single acquisition condition or operating point. Although they do not replace validation on measured detector data, the results demonstrate that \textsc{PET-ODENet} retains its relative advantage under several acquisition-related perturbations without retraining.
\subsection{Model Design Analysis}
The robustness results establish that the advantage of \textsc{PET-ODENet} does not depend on the acquisition conditions, and this subsection turns to the model design that produces it. The analyses isolate whether continuous-depth refinement contributes beyond the convolutional encoder and a comparable discrete refinement block, characterize how the integration horizon and step count trade timing precision against inference cost, and test whether the result depends on the choice of numerical solver. Together, they identify the architectural source of the observed improvement and assess the trade-off between timing precision and inference cost in the numerical configuration used in the main experiments.

\begin{figure*}[t]
    \centering
    \includegraphics[width=0.85\textwidth]{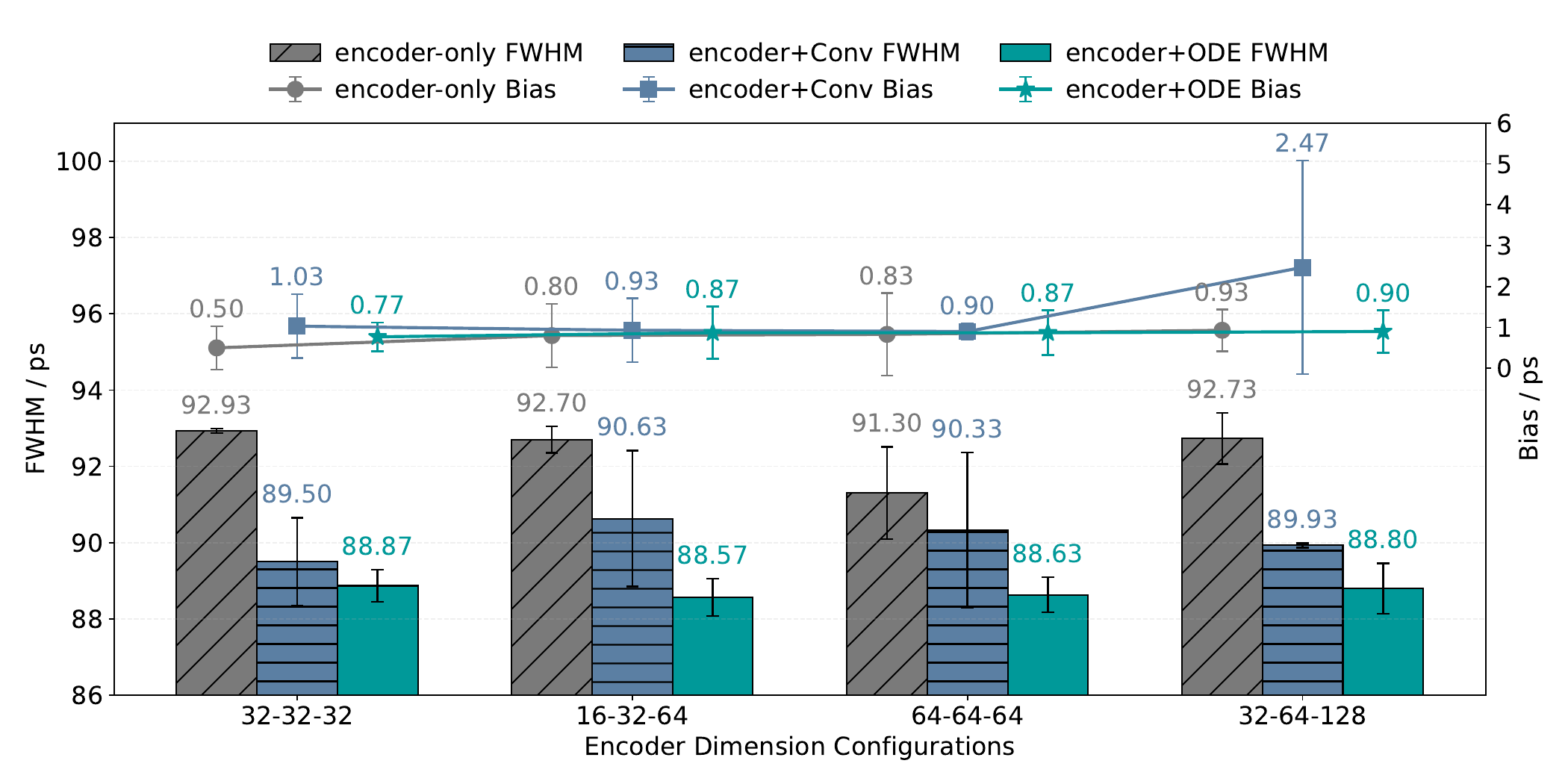}
    \caption{Effect of latent refinement across encoder-width configurations. Detector-level FWHM and bias are compared for encoder-only, discrete convolutional refinement, and ODE-based refinement across four encoder configurations. ODE-based refinement achieves the lowest mean FWHM at every encoder width while maintaining bias near 1 ps, indicating that the improvement is not explained solely by additional post-encoder convolutional processing. Labels such as 32–32–32 denote the hidden dimensions of the three encoder layers.}
    \label{fig:effect_of_ode}
\end{figure*}

\begin{table}[b]
    \centering
    \caption{Effect of Terminal Depth and Euler-Step Count on Timing Performance and Inference Cost}
    \label{tab:ode_ablation}
    \begin{threeparttable}
    \begin{tabular}{lcccc}
        \toprule
        \(t_T\) & Steps & FWHM (ps) & Bias (ps) & Inf. T (ms)\\
        \midrule
        \multirow{5}{*}{1.0} & \text{ }2$^{\dagger}$ & 89.17$\pm$0.45 & 0.94$\pm$0.49 & 1.59$\pm$0.44\\
        & 4 & 89.13$\pm$0.38 & 0.93$\pm$0.67 & 2.56$\pm$0.41\\
        & \text{ }8$^{*}$ & \textcolor{maincolor}{\textbf{88.57$\pm$0.49}} & \textcolor{maincolor}{0.87$\pm$0.64} & 4.51$\pm$0.76\\
        & 16 & 88.70$\pm$0.53 & 0.90$\pm$0.78 & 8.32$\pm$0.89\\
        & 32 & 88.77$\pm$0.42 & 2.90$\pm$2.30 & 16.01$\pm$1.16\\
        \midrule
        \multirow{5}{*}{0.5} & 2 & 89.50$\pm$0.52 & 1.07$\pm$0.55 & 1.59$\pm$0.63\\
        & 4 & 89.20$\pm$0.44 & \textcolor{maincolor}{0.83$\pm$0.40} & 2.57$\pm$0.44\\
        & 8 & 88.87$\pm$0.25 & 0.87$\pm$0.57 & 4.48$\pm$0.89\\
        & 16 & \textcolor{maincolor}{88.83$\pm$0.38} & 1.60$\pm$0.70 & 8.34$\pm$1.01\\
        & 32 & 88.97$\pm$0.21 & 0.87$\pm$0.61 & 16.02$\pm$1.68\\
        \midrule
        \multirow{5}{*}{0.25} & 2 & 91.00$\pm$1.22 &0.90$\pm$0.62 & 1.60$\pm$0.21\\
        & 4 & 88.97$\pm$ 0.40 & 0.97$\pm$0.40 & 2.57$\pm$0.39\\
        & 8 & \textcolor{maincolor}{88.84$\pm$0.23} & \textcolor{maincolor}{\textbf{0.77$\pm$0.40}} & 4.49$\pm$0.97\\
        & 16 & 88.97$\pm$0.31 & 1.53$\pm$0.15 & 8.33$\pm$1.00\\
        & 32 & 88.93$\pm$0.29 & 1.20$\pm$0.20 & 15.98$\pm$1.61\\
        \bottomrule
    \end{tabular}
    \begin{tablenotes}[para,flushleft]
        \footnotesize
        \textit{Note:} $^{*}$ denotes the configuration for \textsc{PET-ODENet} and $^{\dagger}$ denotes the configuration for \textsc{PET-ODENet-Flash}. Bold and highlighted indicates best performing metric across all configurations and within each $t_{T}$, respectively. Steps 1 is omitted from comparison as Neural ODE with 1 step effectively recovers ResNet implementation.
    \end{tablenotes}
    \end{threeparttable}
\end{table}

\subsubsection{Continuous-Depth Refinement}
The contribution of the continuous-depth module is isolated by comparing three variants across four encoder-width configurations. The comparison includes an encoder-only estimator, the same encoder followed by a two-layer discrete convolutional refinement block, and an ODE-based variant whose vector field uses the same two-layer convolutional parameterization. Figure~\ref{fig:effect_of_ode} shows that discrete refinement generally narrows the residual distribution relative to the encoder alone, whereas ODE-based refinement yields the lowest mean FWHM for every tested encoder configuration. Bias remains broadly stable across the three variants, and the ODE-based variant holds it near 1 ps at every width. Because the discrete and ODE refinement modules share the same underlying convolutional structure, the consistent improvement obtained with ODE integration indicates that the gain arises from the continuous-depth refinement procedure rather than merely from additional post-encoder convolutional processing. For the 16–32–64 encoder used in the main experiments, ODE-based refinement provides a further 2.06 ps reduction in FWHM relative to the discrete refinement block.

\subsubsection{Integration Horizon and Discretization}
Integration horizon and numerical discretization are evaluated using the 16–32–64 encoder, with the results reported in Table~\ref{tab:ode_ablation}. Increasing the number of Euler steps from two to eight generally improves timing precision, whereas 16 and 32 steps provide no consistent additional reduction in FWHM and continue to increase inference time, which depends on the step count alone. Across the three horizons, FWHM at a fixed step count lies within the seed-to-seed variation except at two steps, where the shortest horizon is clearly worse. The lowest mean FWHM is obtained at $t_{T}=1$ with eight steps, corresponding to the reference \textsc{PET-ODENet} configuration. At the same integration horizon, the two-step \textsc{PET-ODENet-Flash} configuration increases FWHM by only 0.60 ps while substantially reducing inference time. \textsc{PET-ODENet} and \textsc{PET-ODENet-Flash} therefore provide high-precision and lower-latency operating points, respectively, within the same model architecture. These results characterize the effect of the numerical configuration on the trained estimator and should not be interpreted as evidence of numerical convergence for a fixed ODE solution.

\begin{table}[b]
    \centering
    \caption{Effect of ODE Solver on Timing Performance and Computational Cost}
    \label{tab:ode_solver}
    \setlength{\tabcolsep}{3pt}
    \begin{threeparttable}
    \begin{tabular}{lcccc}
        \toprule
        Solver & FWHM (ps) & Bias (ps) & Tra. (s/ep) & Inf. (ms)\\
        \midrule
        Euler & 88.57$\pm$0.49 & 0.87$\pm$0.64 & 15.4 & 4.51$\pm$0.76\\
        Heun3 & 88.60$\pm$0.36 & 0.83$\pm$0.40 & 43.3 & 12.96$\pm$1.34\\
        RK4 & 88.87$\pm$0.38 & 0.80$\pm$0.53 & 58.5 & 16.76$\pm$2.29\\
        Dopri5 & 88.78$\pm$0.39 & 0.86$\pm$0.69 & 246.1 & 33.95$\pm$3.17\\
        \bottomrule
    \end{tabular}
    \begin{tablenotes}[para,flushleft]
        \footnotesize
        \textit{Note:} Tra. denotes training time in seconds per epoch.
    \end{tablenotes}
    \end{threeparttable}
\end{table}

\subsubsection{Numerical Solver}
The solver comparison in Table~\ref{tab:ode_solver} examines whether the timing advantage depends on the use of explicit Euler integration. The higher-order fixed-step Heun3~\cite{chen2018neural} and RK4 solvers~\cite{hairer1993solving}, each with eight steps, together with the adaptive Dopri5~\cite{dormand1980family} solver, produce FWHM and bias values close to those obtained with Euler. The comparable timing results indicate that the effectiveness of continuous-depth refinement is not specific to a single numerical solver. None of the alternatives improves on the FWHM of the eight-step Euler configuration, however, and each incurs substantially greater training and inference cost. Explicit Euler is therefore retained as the reference solver because it provides the most favorable balance between timing precision and computational efficiency among the evaluated alternatives.

%% file: sections/6_discussion.tex
\section{Discussion}
The results show that \textsc{PET-ODENet} provides an effective balance between timing precision and model efficiency for single-detector gamma arrival-time estimation. It achieves the lowest FWHM among all evaluated methods while using approximately $5\times$, $14\times$, and $192\times$ fewer trainable parameters than CNN, Transformer--CNN, and STFT--ResNet, respectively. The conventional CFD and LED methods remain considerably faster, but their FWHM values are around $125$~ps, well above those of the learning-based approaches. Within the learning-based models, the proposed architecture therefore offers a strong accuracy--efficiency trade-off. The two-step \textsc{PET-ODENet-Flash} configuration further extends this trade-off toward lower latency: compared with the eight-step model, it reduces single-waveform CPU inference time from $4.51$~ms to $1.59$~ms while increasing FWHM by only $0.60$~ps. This suggests that the number of ODE integration steps can be adjusted according to the computational requirements of the application without requiring a different network architecture. 

The ablation results in Figure~\ref{fig:effect_of_ode} show that the gain from \textsc{PET-ODENet} is not simply due to adding more post-encoder processing. Across all tested encoder configurations, the ODE-based model achieves lower FWHM than both the encoder-only and encoder+Conv variants, while bias remains relatively stable. Because the encoder+Conv block and the ODE vector field use the same two-layer convolutional structure, the improvement is mainly attributed to the continuous-depth refinement rather than to additional convolutional layers. The shared vector field is applied repeatedly during ODE integration, which increases the effective refinement depth without increasing the number of parameters at each step. This helps explain how \textsc{PET-ODENet} achieves better timing precision with a compact model.

The integration ablation in Table~\ref{tab:ode_ablation} provides further insight into the behavior of the continuous-depth module. For a fixed terminal depth $t_T$, increasing the number of Euler steps generally reduces FWHM, but using 16 or 32 steps provides no further improvement. These results suggest that sufficient latent refinement is important, but increasing the number of integration steps beyond a moderate level offers limited benefit. The solver comparison leads to a similar conclusion. Heun3, RK4, and Dopri5 achieve timing performance close to that of the eight-step Euler solver, but require considerably longer training and inference times. The explicit Euler solver therefore provides a suitable balance between timing performance and computational cost for this task. 

The additional experiments indicate that the performance advantage of \textsc{PET-ODENet} is maintained under several changes to the input waveform. On the unfiltered dataset containing multi-pulse events, the model continues to achieve the lowest FWHM among the learning-based methods. It also maintains the lowest FWHM across the tested input time shifts, showing that the model is not strongly dependent on a fixed pulse position within the waveform. The subsampling experiment provides a similar result under reduced temporal resolution. Decreasing the sampling rate from 5~GS/s to 2.5~GS/s changes the FWHM of \textsc{PET-ODENet} only slightly, whereas a larger degradation appears at 1~GS/s. This suggests that moderate reductions in sampling rate preserve most of the timing information, while very coarse sampling eventually limits arrival-time estimation. Under increased electronic noise, all models show reduced timing precision, but \textsc{PET-ODENet} retains the lowest FWHM at each tested noise level. Together, these experiments show that the observed improvement is not limited to the nominal simulated test condition and remains present under several controlled perturbations. 

Although the primary objective of this study is detector-level arrival-time estimation, the derived two-detector analysis provides an indication of how these improvements may affect coincidence timing. Using the single-detector residual distributions to estimate the response of two independent and identical detectors, \textsc{PET-ODENet} achieves the lowest synthetic CTR among the evaluated methods. This result is consistent with the improvement observed in single-detector FWHM and suggests that more precise detector-level timestamps can translate into improved coincidence timing. However, the reported CTR is derived from single-detector residual distributions rather than measured from physically paired coincidence events. Direct coincidence measurements are therefore required before drawing conclusions about system-level TOF-PET performance. 

\subsection{Limitation and Future Work}
Several limitations remain. First, the study is based on simulated waveforms. The noise, subsampling, multi-pulse, and time-shift experiments provide controlled tests of several acquisition-related variations, but real detector data may contain additional effects such as calibration drift, detector-to-detector differences, nonlinear electronics, pile-up, and other sources of domain shift. Second, the coincidence analysis is synthetic and does not replace direct evaluation using paired detector measurements. Third, the current numerical study considers a limited set of ODE configurations and solver choices. Future work should therefore focus on validation with experimental detector waveforms, direct coincidence measurements, and evaluation across different detector and acquisition conditions. These studies will be important for determining whether the detector-level improvements reported here translate consistently to practical TOF-PET systems.

%% file: sections/7_conclusion.tex
\section{Conclusion}
We investigated Neural ODE-based continuous-depth modeling for single-detector gamma arrival-time estimation in TOF-PET. \textsc{PET-ODENet} combines convolutional feature extraction with Neural ODE-based continuous-depth latent refinement and achieves the best FWHM among the evaluated methods while using far fewer parameters than the learning-based baselines. The two-step \textsc{PET-ODENet-Flash} further provides a practical accuracy--latency trade-off, retaining most of the timing performance with faster inference. Ablation and robustness studies show that the benefit of ODE-based refinement is consistent across encoder configurations and remains evident under reduced sampling rates, increased noise, multi-pulse waveforms, and input time shifts. These results support continuous-depth learning as a promising and efficient approach for detector-level PET timing, with future work focusing on validation using real detector data and direct coincidence measurements.

\section*{Acknowledgment}
The authors declare the following financial interests/personal relationships which may be considered as potential competing interests with the work reported in this paper. M. Wessels and A. Chakraborty are employees of Siemens Foundational Technologies. M. Bondin, J. Breuer, and M. Judenhofer are employees of Siemens Healthineers. F. Wu and Y. Yang carried out this work primarily during internships at Siemens Foundational Technologies.